\newif\ifreview
\ifreview
\documentclass[prl,preprint,superscriptaddress,amsmath,amssymb,floatfix]{revtex4-2}
\else
\documentclass[prl,reprint,superscriptaddress,amsmath,amssymb,floatfix]{revtex4-2}
\fi

\usepackage{graphicx}
\usepackage{lineno}
\usepackage{color}
\usepackage{url}
\usepackage{bm}
\newcommand{\thickhline}{\noalign{\hrule height 1.2pt}}
\newcommand{\geff}{g_{\text{eff}}^{^{23}\text{Na}, aNN}}
\usepackage[colorlinks=true,linkcolor=blue,citecolor=blue,urlcolor=blue]{hyperref}

\begin{document}

\ifreview\linenumbers\fi

\title{First Direct Search for Galactic $^{23}$Na Axions with the NEON NaI(Tl) Experiment}

\author{Seo Hyun Lee}
\affiliation{IBS School, University of Science and Technology (UST), Daejeon 34113, Republic of Korea}
\affiliation{Center for Underground Physics, Institute for Basic Science (IBS), Daejeon 34126, Republic of Korea}
\author{Sungjin Cho}
\affiliation{Center for Underground Physics, Institute for Basic Science (IBS), Daejeon 34126, Republic of Korea}
\author{Eunju Jeon}
\affiliation{Center for Underground Physics, Institute for Basic Science (IBS), Daejeon 34126, Republic of Korea}
\affiliation{IBS School, University of Science and Technology (UST), Daejeon 34113, Republic of Korea}
\author{Jinyu Kim}
\affiliation{HANARO Utilization Division, Korea Atomic Energy Research Institute (KAERI), Daejeon 34057, Republic of Korea}
\author{Kyungwon Kim}
\affiliation{Center for Underground Physics, Institute for Basic Science (IBS), Daejeon 34126, Republic of Korea}
\author{Sung Hyun Kim}
\affiliation{Center for Underground Physics, Institute for Basic Science (IBS), Daejeon 34126, Republic of Korea}
\author{Sun Kee Kim}
\affiliation{Department of Physics and Astronomy, Seoul National University, Seoul 08826, Republic of Korea}
\author{Yeongduk Kim}
\affiliation{Center for Underground Physics, Institute for Basic Science (IBS), Daejeon 34126, Republic of Korea}
\affiliation{IBS School, University of Science and Technology (UST), Daejeon 34113, Republic of Korea}
\author{Young Ju Ko}
\affiliation{Department of Physics, Jeju National University, Jeju 63243, Republic of Korea}
\author{Byoung-Cheol Koh}
\affiliation{Department of Physics, Chung-Ang University, Seoul 06973, Republic of Korea}
\author{Chang Hyon Ha}
\affiliation{Department of Physics, Chung-Ang University, Seoul 06973, Republic of Korea}
\author{In Soo Lee}
\affiliation{Center for Underground Physics, Institute for Basic Science (IBS), Daejeon 34126, Republic of Korea}
\author{Hyun Su Lee}
\email{hyunsulee@ibs.re.kr}
\affiliation{Center for Underground Physics, Institute for Basic Science (IBS), Daejeon 34126, Republic of Korea}
\affiliation{IBS School, University of Science and Technology (UST), Daejeon 34113, Republic of Korea}
\author{Jaison Lee}
\affiliation{Center for Underground Physics, Institute for Basic Science (IBS), Daejeon 34126, Republic of Korea}
\author{Yoomin Oh}
\affiliation{Center for Underground Physics, Institute for Basic Science (IBS), Daejeon 34126, Republic of Korea}
\author{Kihong Park}
\affiliation{Center for Underground Physics, Institute for Basic Science (IBS), Daejeon 34126, Republic of Korea}
\author{H\'{e}lo\"{i}se Pimbert}
\affiliation{Department of Physics, Jeju National University, Jeju 63243, Republic of Korea}
\author{Gyun Ho Yu}
\affiliation{Center for Underground Physics, Institute for Basic Science (IBS), Daejeon 34126, Republic of Korea}
\collaboration{NEON Collaboration}
\author{Kyu Jung Bae}
\affiliation{Department of Physics, Kyungpook National University, Daegu 41566, Republic of Korea} 
\author{Sedong Shin}
\affiliation{Laboratory of Symmetry and Structure of the Universe, Department of Physics, Jeonbuk National University, Jeonju 54896, Republic of Korea}
\affiliation{School of Physics, Korea Institute for Advanced Study, Seoul 02455, Republic of Korea}
\affiliation{Particle Theory and Cosmology Group, Center for Theoretical Physics of the Universe, Institute for Basic Science, Daejeon 34126, Republic of Korea}
\author{Seokhoon Yun}
\affiliation{Department of Physics, Kyungpook National University, Daegu 41566, Republic of Korea}
\affiliation{Particle Theory and Cosmology Group, Center for Theoretical Physics of the Universe, Institute for Basic Science, Daejeon 34126, Republic of Korea}

\begin{abstract}
Carbon-burning massive stars in the Milky Way are a continuous source of 440~keV axions emitted by thermally excited $^{23}$Na. We report the first direct search for these axions via resonant absorption in the NaI(Tl) crystals of NEON. With an exposure of 11\,494~kg$\cdot$days, no excess is observed, and effective axion-nucleon couplings $2.26 \times 10^{-6} < |\geff| < 1.26 \times 10^{-2}$ are excluded at 90\% credible level. This is the first laboratory limit on the axion-proton coupling at the $10^{-6}$ level. KSVZ axions of 29~eV--1.3~keV are excluded, a lower mass bound nine times below previous laboratory bounds.
\end{abstract}

\maketitle

\textit{Introduction}---The axion is a hypothetical pseudoscalar particle that emerges from the Peccei-Quinn solution to the strong CP problem~\cite{Peccei:1977hh,Weinberg:1977ma,Wilczek:1977pj}. While light axions are extensively searched for via their coupling to photons~\cite{Sikivie:1983ip,ADMX:2021nhd,CAPP:2024dtx,HAYSTAC:2020kwv,CAST:2017uph}, heavier QCD axions with masses in the eV range, such as those of the KSVZ~\cite{Kim1979,Shifman1980} and DFSZ~\cite{Dine1981,Zhitnitsky1980} models, have largely evaded detection. A particularly elusive region is the ``Turner window''~\cite{Turner1990}: hadronic axions with masses above about 1~eV. In this regime, sufficiently strong axion-nucleon couplings lead to axion trapping within the proto-neutron star, weakening the conventional SN1987A cooling bound~\cite{SN1987A,Raffelt:2006cw,Caputo:2024oqc}. The remaining constraints in this region come mainly from the absence of an axion-induced photon excess in Kamiokande-II in coincidence with SN1987A~\cite{Engel1990} and, at larger couplings, from solar axions in the Sudbury Neutrino Observatory (SNO)~\cite{Bhusal2021,Haxton_Na23_Arxiv2}. While the cooling bound depends primarily on axion production and transport within the proto-neutron star, the Kamiokande-II constraint additionally depends on axion absorption by nuclei in the surrounding stellar material, which can substantially suppress the flux reaching Earth~\cite{Haxton_Na23_Arxiv2,Lella2024}. These uncertainties motivate complementary terrestrial searches that do not rely on modeling SN1987A.

The axion couples to nucleons through the interaction~\cite{Haxton_Na23_Arxiv2}
\begin{equation}
\mathcal{L}_{aNN} = \frac{\partial_\mu a}{2m_N}\left(g_{app}\,\bar{p}\gamma^\mu\gamma_5 p + g_{ann}\,\bar{n}\gamma^\mu\gamma_5 n\right) ,
\label{eq:lagrangian}
\end{equation}
where $m_N$ is the nucleon mass and $g_{app}$ and $g_{ann}$ are the dimensionless axion-proton and axion-neutron couplings. In hadronic axion models such as the KSVZ model, in which these couplings are induced by the axion-gluon coupling, the proton coupling dominates, while the neutron coupling is compatible with zero~\cite{GrilliDiCortona2016}.

Laboratory searches for nucleon-coupled stellar axions have focused on solar axions from the 14.4~keV transition of $^{57}$Fe~\cite{Haxton1991,Moriyama1995} and the 9.4~keV transition of $^{83}$Kr, reaching $m_a \le 145$~eV~\cite{Derbin2011} and $m_a \le 100$~eV~\cite{Gavrilyuk2015Kr} (95\% CL) for hadronic axions, respectively. However, both nuclei have an unpaired valence neutron, which suppresses their sensitivity to the proton-dominated couplings of hadronic axion models, and their effective couplings can even vanish within current uncertainties~\cite{Derbin2009,GrilliDiCortona2016}. Searches with the 477.6~keV transition of $^7$Li are sensitive to the proton coupling but have reached only $m_a < 6.7$~keV (90\% CL)~\cite{Krcmar2001,Belli2012Li7,AMoRE2026}.

Recently, Haxton \textit{et al.} pointed out that the carbon-burning massive stars of the Milky Way are a continuous source of monoenergetic 440~keV axions emitted by $^{23}$Na~\cite{Haxton_Na23_PRL2025,Haxton_Na23_Arxiv1,Haxton_Na23_Arxiv2}, which can be detected through resonant absorption by $^{23}$Na in NaI(Tl) crystals. Because production and detection proceed through the same nuclear transition, the expected signal depends on the axion-nucleon coupling alone. However, no search with experimental data has been reported so far. In this Letter, we present the first such search, using the NEON (Neutrino Elastic-scattering Observation with NaI) experiment~\cite{NEON:2022hbk,NEON:2024Upgrade}, with the details of the analysis given in a companion paper~\cite{NEON_Na23_PRD}.

\textit{Galactic $^{23}$Na axions}---The axion emission of carbon-burning stars and the resulting signal in NaI(Tl) were calculated in Refs.~\cite{Haxton_Na23_PRL2025,Haxton_Na23_Arxiv1,Haxton_Na23_Arxiv2}, which we follow here. During carbon burning in stars with masses $M \gtrsim 7.5 M_\odot$, about $0.1 M_\odot$ of $^{23}$Na per star is kept at $T \sim 10^9$~K, where its 440~keV first excited state has a thermal occupation of about 1\%. Because this state is continuously repopulated and can de-excite in part by axion emission, the $^{23}$Na nuclei may act as thermal ``axion pumps''~\cite{Haxton_Na23_PRL2025,Revel2026Betelgeuse}. Several hundred such stars are burning carbon in the Milky Way at any given time, yielding a continuous flux of 440~keV axions at Earth. For this M1 transition, the couplings of Eq.~(\ref{eq:lagrangian}) enter only through the effective coupling~\cite{Haxton_Na23_Arxiv2}
\begin{equation}
\geff \simeq g_{app} - 0.062\,g_{ann} ,
\label{eq:geff}
\end{equation}
where the small weight of $g_{ann}$ reflects the unpaired proton of $^{23}$Na.

Because the flux at Earth is the combined emission of a limited number of stars, it is a statistical quantity. Its median in the free-streaming regime reads~\cite{Haxton_Na23_PRL2025,Haxton_Na23_Arxiv2}
\begin{equation}
\langle \phi_a^{\text{galactic}} \rangle = 0.214 \times 10^6 \left| \frac{\geff}{10^{-7}} \right|^2 \text{ cm}^{-2}\text{s}^{-1},
\label{eq:fluxmedian}
\end{equation}
and its probability distribution, $P[\phi]$, is described by a split Gaussian/Lorentzian form with a most probable value of 0.81 times the median and a long tail toward larger fluxes, which reflects the possibility of a nearby carbon-burning star~\cite{Haxton_Na23_Arxiv2}.

In the detector, an axion is resonantly absorbed by a $^{23}$Na nucleus, which de-excites by emitting a 440~keV $\gamma$ ray, so that a NaI(Tl) crystal serves as both target and detector. The absorption cross section averaged over the thermally broadened axion line is~\cite{Haxton_Na23_Arxiv2}
\begin{equation}
\langle \sigma \rangle = 0.533 \times 10^{-40} \sqrt{\frac{10^9\,\text{K}}{T}} \left| \frac{\geff}{10^{-7}} \right|^2 \text{ cm}^2 .
\label{eq:sigmanum}
\end{equation}
With $N_{^{23}\text{Na}} = 4.02 \times 10^{24}$ nuclei per kilogram of NaI(Tl) and $T = 10^9$~K, the expected absorption rate for the median flux is
\begin{equation}
\begin{split}
R &= \langle \phi_a^{\text{galactic}} \rangle \, \langle \sigma \rangle \, N_{^{23}\text{Na}} \\
  &= 3.96 \times 10^{-6} \left| \frac{\geff}{10^{-7}} \right|^4 \text{counts/kg/day}.
\end{split}
\label{eq:rate}
\end{equation}
Equation~(\ref{eq:rate}) holds for $|\geff| \lesssim 10^{-5}$, where the stellar medium is optically thin to axions. At larger couplings, the increasing optical depth due to resonant reabsorption eventually suppresses the escaping axion flux~\cite{Haxton_Na23_Arxiv1,Haxton_Na23_Arxiv2}.

\textit{Experiment and data}---NEON is located 23.7~m from the core of reactor unit-6 of the Hanbit Nuclear Power Plant in Yeonggwang, South Korea, with an overburden of about 20~m water equivalent~\cite{NEON:2022hbk}. Six NaI(Tl) crystals with a total mass of 16.7~kg are immersed in 800 liters of liquid scintillator (LS), which serves as an active veto, inside a shield of lead and polyethylene~\cite{NEON:2022hbk,NEON:2024Upgrade}. The energy scale and resolution are calibrated with internal and external $\gamma$-ray peaks~\cite{COSINE-100:2024log,NEON_Na23_PRD}, and the resolution at 440~keV is $\sigma = 15$--20~keV.

The data were taken between April 2022 and January 2025, under both reactor-on and reactor-off conditions~\cite{NEON_ALP2024}. Events following large energy depositions in a crystal are vetoed to suppress phosphorescence, and events with an LS energy deposition above 5~MeV are rejected as muon candidates. Events accompanied by a signal in another crystal or by an LS signal exceeding 115~keV are classified as multiple-hit events, and all others as single-hit events. With the live time of the data passing the run-quality selection corrected for the dead time, the exposure is 11\,494~kg$\cdot$days~\cite{NEON_Na23_PRD}.

\textit{Signal search}---When the 440~keV $\gamma$ ray is fully absorbed in the crystal in which it is emitted, the signal appears as a peak at 440~keV in the single-hit energy spectrum. The probability $\varepsilon_c$ that the $\gamma$ ray is recorded as a single-hit event in the 400--500~keV fit window, evaluated for each crystal $c$ with a Geant4 simulation~\cite{GEANT4:2002zbu,NEON_Na23_PRD}, is 0.45--0.50, with an exposure-weighted average of 0.49.

The background is described by a model built from Geant4 simulations of the internal and external radioactive contaminants and of $\gamma$ rays from the surrounding rock and concrete, and from a data-driven template of muon-induced events~\cite{cosinebg,COSINE-100:2021bkg,COSINE-100:2024ola,NEON_ALP2024,NEON_Na23_PRD}. Around 440~keV, it is a smooth continuum dominated by rock $\gamma$ rays, and no known component produces a peak.

The single-hit spectra of the six crystals were fitted simultaneously in a Bayesian framework~\cite{COSINE-100:2021xqn,COSINE-100:2024nfa,COSINE-100:2025wimp}. The expected number of signal events in crystal $c$ with mass $M_c$ and live time $t_c$ is $R\,\varepsilon_c M_c t_c$, with the absorption rate $R$ common to all crystals. The background normalizations were constrained by the background model, and the systematic uncertainties of the background model and of the energy calibration and resolution were included as nuisance parameters with Gaussian priors. The posterior probability density of $R$, with a prior constant for $R \geq 0$, was obtained by marginalizing over the nuisance parameters. The systematic uncertainties increase the upper limit on $R$ by 17\%, mainly through the energy calibration (12\%) and the spectral shape of the rock $\gamma$ rays (9\%)~\cite{NEON_Na23_PRD}.

\begin{figure}[tbp]
    \centering
        \includegraphics[width=\columnwidth]{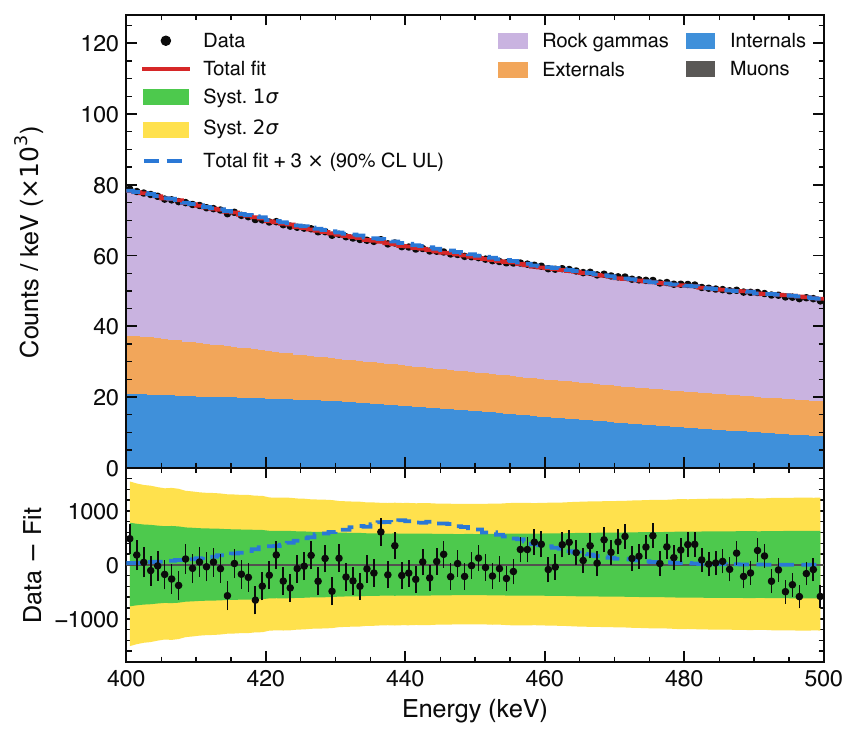}
    \caption{(top) Single-hit energy spectrum summed over the six crystals, with the best fit (red line) and the best fit plus a signal of three times the 90\% CL upper limit (blue dashed line). Filled histograms show the fitted background components. (bottom) Residuals with respect to the best fit, compared with the same signal. The green and yellow bands indicate the post-fit $1\sigma$ and $2\sigma$ systematic uncertainties.}
    \label{fig:spectrum_fits}
\end{figure}

\begin{figure}[tbp]
    \centering
    \includegraphics[width=\columnwidth]{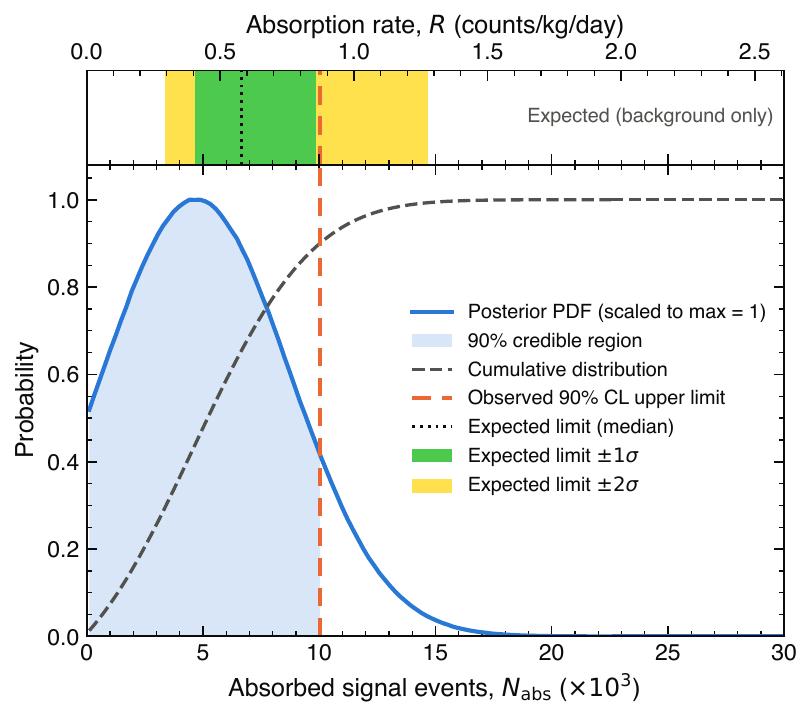}
    \caption{(bottom) Posterior probability density (blue line, scaled to a maximum of one) and cumulative distribution (gray dashed line) of the number of absorbed axion events. The vertical dashed line indicates the 90\% CL upper limit, corresponding to 0.87 counts/kg/day (top axis). (top) Median (dotted line) and $\pm 1\sigma$ (green) and $\pm 2\sigma$ (yellow) bands of the upper limits expected from background-only pseudo-experiments.}
    \label{fig:posterior_limit}
\end{figure}

\textit{Results}---Figure~\ref{fig:spectrum_fits} shows the summed single-hit spectrum together with the fit, in which no significant excess is found at 440~keV. We quote results in terms of the efficiency-corrected number of absorbed axion events, $N_{\text{abs}} = R \sum_c M_c t_c$. The posterior probability density (Fig.~\ref{fig:posterior_limit}) has its most probable value at $R = 0.41^{+0.30}_{-0.29}$~counts/kg/day, and at $R = 0$ it is still 50\% of its maximum. We therefore set a Bayesian upper limit at the 90\% credible level (CL) of $N_{\text{abs}} < 1.00 \times 10^4$, or
\begin{equation}
R < 0.87~\text{counts/kg/day} \quad (90\%~\text{CL}).
\end{equation}
The median limit expected from background-only pseudo-experiments is 0.58~counts/kg/day, with 68\% of them yielding limits between 0.41 and 0.86~counts/kg/day~\cite{NEON_Na23_PRD}.

The result is supported by several cross-checks, which are described in the companion paper~\cite{NEON_Na23_PRD}. A fit in which the background of each crystal is described by a third-order polynomial, independent of the background model, gives $R < 0.83$~counts/kg/day. Its best fit, $R = -0.14 \pm 0.55$~counts/kg/day, is compatible with zero, and the difference from the main fit reflects the different descriptions of the background under the peak. Fast neutrons could produce 440~keV $\gamma$ rays through $^{23}$Na$(n,n'\gamma)$ in the crystals. However, a comparison of the reactor-on and reactor-off data shows no reactor-correlated 440~keV component, and no 440~keV peak is found in the multiple-hit events, a control sample for neutron- and muon-induced backgrounds. Any such contribution would be fitted as signal and would make the limit conservative.

To convert the limit on $R$ into a limit on the coupling, the likelihood of the expected signal was marginalized over $P[\phi]$, with a prior flat in the expected signal rate~\cite{NEON_Na23_PRD}. In the transparent regime, Eq.~(\ref{eq:rate}) gives the lower boundary of the excluded couplings. At larger couplings, we use the expected signal including the stellar opacity calculated in Ref.~\cite{Haxton_Na23_Arxiv2}, rescaled to the NEON exposure and detection efficiency. This yields
\begin{equation}
2.26 \times 10^{-6} < |\geff| < 1.26 \times 10^{-2} \quad (90\%~\text{CL}).
\label{eq:grange}
\end{equation}
Because the signal rate scales as $|\geff|^4$ in the optically thin regime, the lower boundary depends only weakly on the flux: a change in the flux by a factor of two would change it by a factor of 1.19. In contrast, the upper boundary relies on stellar reabsorption and is therefore sensitive to uncertainties in the assumed stellar profiles. Only the statistical variations in the predicted flux are included in Eq.~(\ref{eq:grange}), while uncertainties in the underlying model of the Galactic population of carbon-burning stars are not.

\begin{figure}[tbp]
    \centering
    \includegraphics[width=\columnwidth]{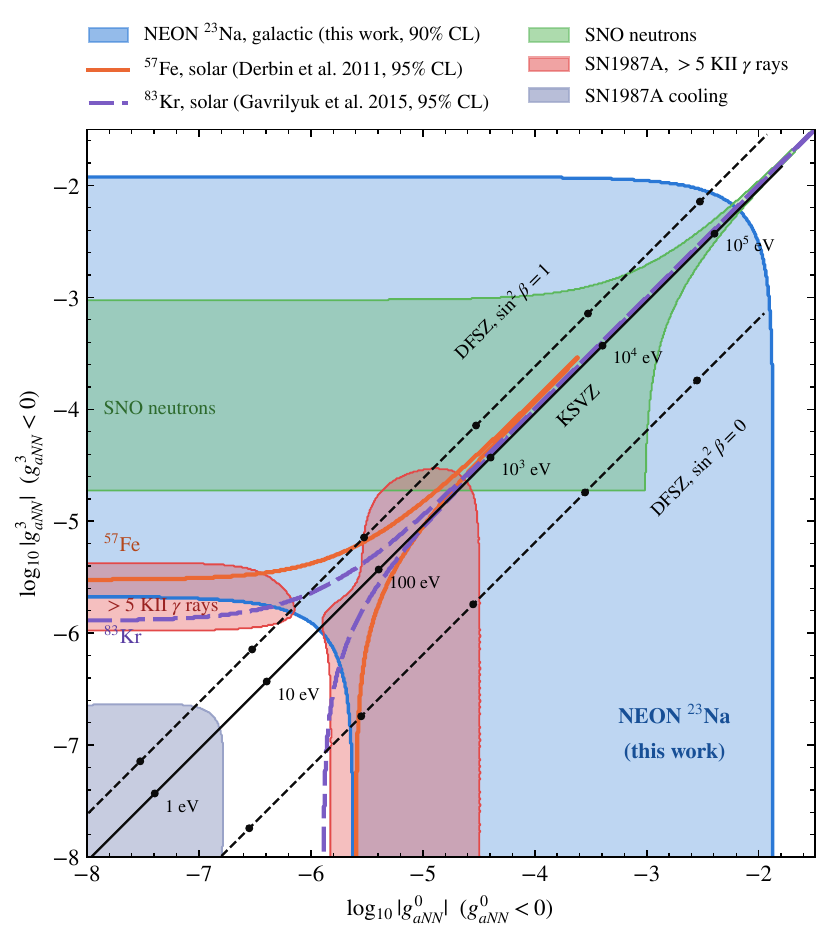}
    \caption{Isoscalar and isovector axion-nucleon couplings excluded by this work (blue, 90\% CL) for equal signs of $g^0_{aNN}$ and $g^3_{aNN}$, in the representation of Ref.~\cite{Haxton_Na23_Arxiv2}. The case of opposite signs is shown in Ref.~\cite{NEON_Na23_PRD}. The upper boundary of the NEON region is due to reabsorption in the carbon-burning stars. Also shown are the constraints from SN1987A cooling~\cite{Caputo:2024oqc}, neutron production in SNO by solar axions~\cite{Bhusal2021,Haxton_Na23_Arxiv2}, and Kamiokande-II $\gamma$-ray events following axion absorption on $^{16}$O~\cite{Engel1990}, as re-evaluated in Ref.~\cite{Haxton_Na23_Arxiv2}. The orange solid and purple dashed lines are the boundaries of the regions excluded by the solar $^{57}$Fe~\cite{Derbin2011} and $^{83}$Kr~\cite{Gavrilyuk2015Kr} searches (95\% CL), which lie on the side of larger couplings. The black lines are the KSVZ and DFSZ ($\sin^2\beta = 0$ and 1) QCD axion trajectories, with dots marking decades in the axion mass. The blue region assumes that the axions reach Earth without decaying (see Table~\ref{tab:mass} for QCD axions).}
    \label{fig:isospin}
\end{figure}

Figure~\ref{fig:isospin} shows the result in the plane of the isoscalar and isovector couplings, $g^0_{aNN} = (g_{app} + g_{ann})/2$ and $g^3_{aNN} = (g_{app} - g_{ann})/2$, in which $\geff \propto 0.884\,g^0_{aNN} + g^3_{aNN}$, for couplings of equal sign, as predicted for the KSVZ and DFSZ axions. NEON excludes the plane above $|g^{0,3}_{aNN}| \sim 2 \times 10^{-6}$, up to the stellar reabsorption limit at $\sim 10^{-2}$. The solar $^{57}$Fe and $^{83}$Kr searches lose sensitivity where the proton coupling dominates, close to $g^0_{aNN} = g^3_{aNN}$. This region, which contains the KSVZ axion, is covered by NEON. The $^{83}$Kr search, interpreted with single-particle estimates of the nuclear matrix elements, constrains the axion-neutron coupling, $|g_{ann}| = |g^0_{aNN} - g^3_{aNN}| \le 1.29 \times 10^{-6}$ (95\% CL)~\cite{Gavrilyuk2015Kr}, and is more stringent than the present result where this coupling is sizable. This is the case in particular for couplings of opposite sign~\cite{NEON_Na23_PRD}, where the $^{23}$Na effective coupling vanishes along one direction and the narrow wedge left open by NEON is covered by the solar searches. The excluded region encompasses most of the parameter space constrained by SNO and by the Kamiokande-II $\gamma$-ray events from SN1987A, and extends down to the vicinity of the SN1987A cooling bound. Like the present search, the SNO bound combines a stellar axion source with a terrestrial detector, but it constrains only the isovector coupling and starts at couplings an order of magnitude larger. The reach of the SN1987A constraints in this regime is under debate~\cite{Lella2024,Haxton_Na23_Arxiv2,Caputo:2024oqc}, whereas the present result is independent of supernova modeling.

For QCD axions, the KSVZ model predicts $|\geff| = 7.72 \times 10^{-8}\,(m_a/\text{eV})$, while the DFSZ model predicts 2.84--$10.4 \times 10^{-8}\,(m_a/\text{eV})$ for $\sin^2\beta$ between 0 and 1~\cite{GrilliDiCortona2016,Haxton_Na23_Arxiv2}. At keV masses, the axions decay into two photons before reaching Earth, which, rather than the stellar opacity, determines the upper boundary of the excluded masses, evaluated for an effective source distance of 10~kpc~\cite{NEON_Na23_PRD}. The resulting excluded mass ranges are listed in Table~\ref{tab:mass}, and for the KSVZ axion we obtain
\begin{equation}
29~\text{eV} \lesssim m_a \lesssim 1.3~\text{keV} \quad (90\%~\text{CL}).
\end{equation}

\begin{table}[tbp]
    \centering
    \caption{Axion masses excluded by this work (90\% CL), compared with the lower mass bounds of the solar-axion searches with $^{57}$Fe~\cite{Derbin2011} (95\% CL), $^{83}$Kr~\cite{Gavrilyuk2015Kr} (95\% CL), and $^7$Li~\cite{AMoRE2026} (90\% CL), evaluated with the same QCD axion couplings~\cite{GrilliDiCortona2016,NEON_Na23_PRD}.}
    \label{tab:mass}
    \renewcommand{\arraystretch}{1.25}
    \begin{tabular}{lcccc}
        \thickhline
        Model ($\sin^2\beta$) & NEON $^{23}$Na & $^{57}$Fe & $^{83}$Kr & $^7$Li \\
        \thickhline
        KSVZ & 29~eV--1.3~keV & 274~eV & 392~eV & 5.5~keV \\ \hline
        DFSZ (0) & 80~eV--1.7~keV & 95~eV & 49~eV & 14.1~keV \\ \hline
        DFSZ (0.5) & 34~eV--1.8~keV & 1.35~keV & 167~eV & 6.4~keV \\ \hline
        DFSZ (1) & 22~eV--1.8~keV & 83~eV & 31~eV & 4.2~keV \\
        \thickhline
    \end{tabular}
\end{table}

The published solar limits in Table~\ref{tab:mass}, derived with older parametrizations of the hadronic axion couplings, were converted to the same QCD axion couplings~\cite{GrilliDiCortona2016} as used for NEON~\cite{NEON_Na23_PRD}. For the KSVZ axion, the lower mass bound of 29~eV is a factor of 9 below that of the $^{57}$Fe search, a factor of 13 below that of the $^{83}$Kr search, and a factor of 190 below that of the $^7$Li search. The $^{83}$Kr bound for this model relies on its small axion-neutron coupling, which is compatible with zero within its uncertainty~\cite{GrilliDiCortona2016}. A later conference report of the $^{83}$Kr search gives $|g_{ann}| \le 1.02 \times 10^{-6}$~\cite{Gavrilyuk2018Kr}, which would lower its mass bounds by 21\%. For DFSZ axions, NEON gives the lowest bound for $\sin^2\beta \gtrsim 0.09$, and the improvement is particularly large where the neutron-dominated couplings of $^{57}$Fe and $^{83}$Kr are suppressed by cancellations, as for $\sin^2\beta \approx 0.5$. Only for $\sin^2\beta \lesssim 0.09$ is the $^{83}$Kr bound lower. The proton-dominated $^{23}$Na coupling cannot be suppressed in this way for KSVZ and DFSZ axions. KSVZ axions with masses of about 4--29~eV, between the conservative SN1987A trapping limit~\cite{Caputo:2024oqc} and the present lower bound, are not covered by this search. QCD axions in the excluded mass range are also subject to stellar-evolution bounds through their couplings to photons and electrons~\cite{Ayala:2014pea,Capozzi:2020cbu} and to cosmological bounds on hot dark matter~\cite{Notari2023}, whereas the present limits rely on the axion-nucleon coupling alone.

\textit{Conclusion}---We have performed the first direct search for Galactic 440~keV axions from $^{23}$Na, using 11\,494~kg$\cdot$days of NEON data. The result provides the first laboratory constraint on the axion-proton coupling at the $10^{-6}$ level and, for the KSVZ model and most of the DFSZ parameter space, the most stringent lower mass bound of laboratory searches for nucleon-coupled stellar axions. It is independent of supernova modeling, relying on a laboratory measurement and on the hydrostatic carbon-burning phase of massive stars. Because the signal rate scales as the fourth power of the coupling, the coupling limit improves only as the eighth root of the ratio of exposure to background. Combined data from current and future NaI(Tl) arrays, such as COSINE-100~\cite{COSINE-100:2024nfa}, COSINE-100U~\cite{COSINE-100U:2025}, COSINE-200~\cite{COSINE:2020egt}, and ANAIS-112~\cite{Amare:2025dfq}, may extend the search toward the SN1987A trapping limit.

\textit{Acknowledgments}---We thank the Korea Hydro and Nuclear Power (KHNP) company for the help and support provided by the staff members of the Safety and Engineering Support Team of Hanbit Nuclear Power Plant 3 and the IBS Research Solution Center (RSC) for providing high performance computing resources.
This work is supported by the Institute for Basic Science (IBS) under Project Code IBS-R016-A1 and the National Research Foundation (NRF) grant funded by the Korean government (MSIT) (NRF-2021R1A2C1013761, NRF-2021R1A2C3010989, and RS-2026-25587387), Republic of Korea. The work of KJB is supported by the NRF with Grant Nos.~RS-2022-NR070836 and RS-2025-24523746. The work of SS is supported by the IBS under Project Code IBS-R018-D1 and by the NRF with Grant No.~RS-2025-00562917. The work of SY is supported by the Basic Science Research Program through the NRF funded by the Ministry of Education (No.~RS-2026-25571203).

\textit{Data availability}---All data and materials used in this analysis are presented in this Letter and the companion paper~\cite{NEON_Na23_PRD}. Additional data are available from the corresponding author upon reasonable request.

\end{document}